# Chromium reshapes deformation and damage in tungsten carbide-cobalt composites

Zheng Zhong[1]†, Jianfeng Cai[2]†, Hongjian Chen[3], Yifan Zheng[4], Jiacheng Shen[1], Kaibo Zou[1], Bowen Huang[1], Zhuoming Xie[5], Chao Yin[6], Shequan Wang[6], Hao Zhang[6*], Wangyu Hu[1*], Jie Hou[1*]

1. *College of Materials Science and Engineering, State Key Laboratory of Cemented Carbide, Hunan University, Changsha 410082, China.*
2. *School of Physics and Electronics, Hunan University, Changsha 410082, China.*
3. *State Key Laboratory of Metal Matrix Composites, School of Materials Science and Engineering, Shanghai Jiao Tong University, Shanghai 200240, China.*
4. *University Central Facility, Eastern Institute of Technology, Ningbo 315200, China.*
5. *Key Laboratory of Materials Physics, Institute of Solid State Physics, Chinese Academy of Sciences, Hefei 230031, China.*
6. *State Key Laboratory of Cemented Carbide, Zhuzhou, Hunan 412000, China.*

† *These authors contributed equally to this work*

* *Corresponding authors: zhanghao19790324@163.com, wyuhu@hnu.edu.cn (Wangyu Hu), jiehou@hnu.edu.cn (Jie Hou)*

## Abstract

Alloying modifies the chemistry of interfaces and metallic phases in metal-ceramic composites, influencing how these materials deform and fail. Chromium is widely used to inhibit grain growth in tungsten carbide-cobalt, yet its effects on local deformation and damage remain poorly understood. Here, we develop a W-C-Co-Cr machine-learning interatomic potential and employ molecular dynamics simulations to investigate these effects. Chromium preferentially segregates to misfit-dislocation nodes and lines, pinning the interfacial network and impeding sliding, while facilitating partial-dislocation nucleation and emission into cobalt. Under normal tension, increasing chromium content shifts damage from void growth within cobalt toward interfacial decohesion, reducing the deformation work density by up to 49%. Dissolved chromium also promotes deformation-induced FCC-HCP transformation in cobalt, consistent with its reduction of the stacking-fault energy. These findings link the local distribution of chromium to the mechanisms of deformation and failure, providing an atomistic basis for alloy design beyond grain refinement.

**Key Words:** Metal-ceramic interfaces; Solute segregation; Interfacial fracture; Phase transformation; Machine-learning interatomic potentials;

# Introduction

The combination of ductile metals with hard ceramic phases is a widely used strategy for developing high performance wear and load bearing materials. From metal matrix composites and protective coatings to cemented carbides, this approach combines the resistance of ceramics to deformation and the capacity of metals to accommodate plastic strain[1-5]. The mechanical performance of these materials largely depends on how the constituents transfer load across interfaces. Differences in bonding and deformation behavior make these interfaces important sites for stress concentration, plastic accommodation and damage. Alloying provides a powerful way to modify these processes by changing local chemistry, through both solute segregation at interfaces and solutes dissolved in the metallic phase[6,7]. Understanding how alloying affects the mechanical response of these two environments is therefore important for linking composition to deformation and damage in metal-ceramic systems.

Tungsten carbide-cobalt (WC-Co) cemented carbides provide a representative system for examining this problem, where hard WC grains provide resistance to wear, while the Co binder connects the grains and accommodates plastic deformation, thereby contributing to toughness. Chromium (Cr) is one of the most common alloying additions in WC-Co systems, typically introduced as $Cr_3C_2$ to suppress WC grain growth and increase hardness[8]. However, this hardening is often accompanied by a reduction in fracture toughness. Yet it’s difficult to separate the contributions of WC grain refinement and Cr-induced changes in the Co binder and phase boundaries to this trade-off. Advances in atom probe tomography (APT) and atomic resolution electron microscopy have revealed that Cr preferentially segregates to WC/Co phase interfaces and selected WC/WC grain boundaries, where it may form atomic-scale segregation layers or ordered interfacial superstructures[9-13].

At semi-coherent WC/Co interfaces, lattice mismatch is accommodated by networks of misfit dislocations, creating spatially heterogeneous atomic environments. Although Cr enrichment at these interfaces has been experimentally established, how Cr is distributed within the dislocation network and how it affects partial-dislocation emission, interfacial sliding and tensile damage remain unclear. In addition to the interface, Cr also remains in solid solution within the Co binder. Our previous work showed that Cr lowers the stacking-fault energy (SFE) of Co and stabilizes the hexagonal close-packed (HCP) structure relative to the face-centered cubic (FCC) structure[14]. Understanding how Cr affects deformation at WC/Co interfaces and within the Co binder therefore requires direct atomistic insights into the underlying deformation mechanisms.

Atomistic simulations based on empirical interatomic potentials have proved valuable for investigating interfacial structures and properties of metal-ceramic systems[15-18]. However, owing to the lack of suitable potentials, studies of alloying effects in WC/Co have largely been limited to density functional theory (DFT) calculations of interfacial energetics and thermodynamics[19-25]. The spatial and temporal scales accessible to DFT limit direct simulations of extended misfit-dislocation networks, finite-temperature solute redistribution and defect motion under load. Machine-learning interatomic potentials (MLP) offer a practical route to bridge this spatiotemporal gap, enabling multicomponent atomistic simulations to approach DFT accuracy while extending to complex interfaces and large scale deformation of the binder phase[26].

In this work, we developed a neuroevolution potential for W-C-Co-Cr, which enables molecular dynamics (MD) simulations to investigate the roles of Cr at the WC/Co interface and within the Co binder phase. At a representative semi-coherent interface, Cr preferentially accumulates near misfit-dislocation nodes at low concentrations, with enrichment extending along dislocation lines as Cr content increases. Our results show that Cr segregation increases resistance to interfacial sliding, facilitates partial-dislocation nucleation and bow-out toward Co binder, and reduces interfacial fracture resistance. By contrast, Cr retained in solid solution promotes binder-phase transformation toward hcp structures by modifying phase stability. These findings show how Cr alters plastic accommodation and interfacial damage in WC-Co, revealing mechanical effects that cannot be inferred from grain size alone.

# Results

## Development and validation of the W-C-Co-Cr MLP

We start by developing a MLP for W-C-Co-Cr, using a DFT reference dataset spanning diverse chemical and structural environments. The dataset comprises 9260 configurations containing 881,020 atom configurations, encompassing dimers, clusters, elemental and compound bulk structures, surfaces, and WC/Co solid-solid and solid-liquid interfaces (see Supplementary Table S1 for detailed breakdown of the configuration types and their numbers). These configurations were generated primarily through random structural perturbations and ab initio molecular dynamics (AIMD), supplemented by sampling with a pretrained NEP89 model for more complex environments, particularly liquids. Farthest-point sampling was then used to select representative configurations and reduce data redundancy.

A particular consideration in constructing the dataset was given to the structural complexity of the semi-coherent WC/Co interface. The computational cost of DFT generally restricts interface calculations to relatively small supercells, which often require in-plane lattice matching and cannot resolve extended misfit-dislocation networks of a realistic semi-coherent interface. We therefore included WC/Co interface models with different lateral dimensions in the training set, thus sampling a wider range of interfacial strain states and local coordination environments. The resulting configurational diversity was examined using principal component analysis (PCA) of the NEP descriptors (Fig. 1a). Configurations with different compositions and structural types occupy broadly distributed, partly overlapping regions in the projected space, illustrating the diversity of bulk and interfacial environments represented in the training dataset.

We next evaluated the accuracy of the trained NEP by comparing its predictions with the DFT reference data (Fig. 1b, c). The NEP predictions agreed closely with the DFT reference data, yielding a root-mean-square error (RMSE) of 4.63 meV $atom^{-1}$ and 146.21 meV $Å^{-1}$ in energy and force predictions with an $R^2$ of 0.99 and 0.98, respectively. These results show that, despite the broad ranges of energies and forces represented in the dataset, the NEP accurately reproduces the reference energies and atomic forces across the sampled chemical and structural environments.

Beyond reproducing the reference energies and forces, we further assessed the potential against selected material properties. The predicted lattice parameters and elastic constants of FCC and HCP Co agreed with reference values, as did the vacancy formation energies, solution energies, surface energies and interfacial energies (Supplementary Tables S2-S5). The NEP also reproduced the DFT energy-volume curves of FCC Co, HCP Co and WC, including the positions and curvatures of the energy minima (Supplementary Fig. S1). For FCC Co, the predicted melting point was 1,750 K, close to the experimental value of 1770 K. Together, these comparisons demonstrate the performance of the NEP beyond the reference energy and force data, particularly in describing structural, defect and interfacial properties relevant to the subsequent simulations of Cr segregation and deformation.

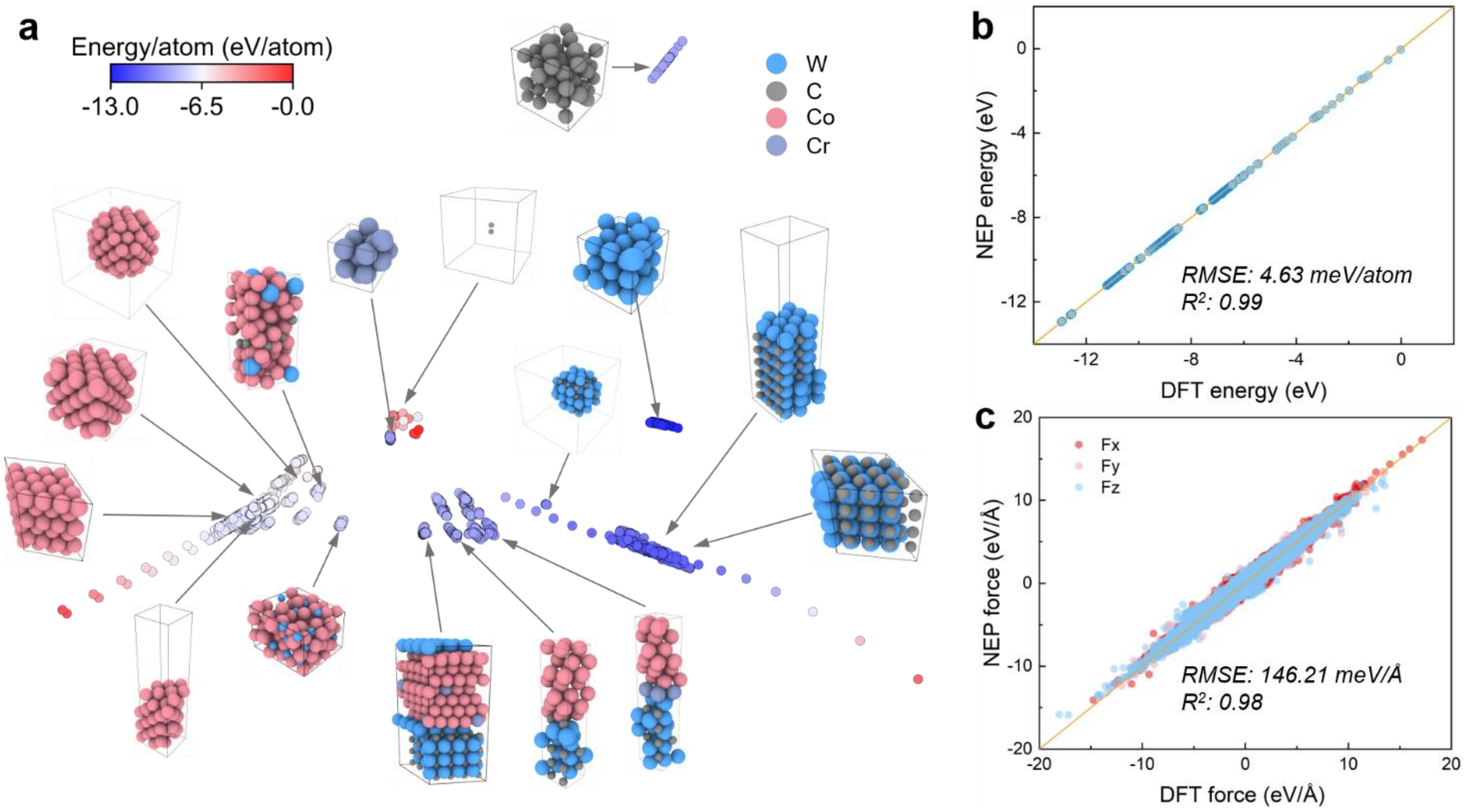

**Fig. 1 | Configurational-space distribution of the W-C-Co-Cr NEP training dataset and agreement between NEP and DFT. a** Two-dimensional PCA projection of the NEP descriptors of the training configurations. Each point represents one configuration and is colored according to its energy per atom. Representative atomic structures are shown, with blue, grey, pink and purple spheres denoting W, C, Co and Cr atoms, respectively. **b** Comparison of NEP-predicted energies with DFT reference values. **c** Comparison of NEP-predicted atomic forces with DFT reference values. Red, pink and light-blue points denote the force components along the x, y and z directions, respectively.

## Cr segregation at the semi-coherent WC/Co interface

After validating the accuracy of the NEP potential, we next examined Cr segregation at a representative semi-coherent $WC_{0001}/Co_{111}$ interface through a bi-crystal model. A lattice mismatch of approximately 15% between WC and Co resulted in a periodic triangular network of misfit dislocations in the relaxed bi-crystal model, accompanied by alternating local FCC and HCP stacking regions

(Supplementary Fig. S2).

We first evaluated the site preference of Cr by calculating segregation energies across the smallest periodic repeat unit of the misfit-dislocation network. The segregation energy was defined as

$$E_{\mathrm{b}} = E_{\mathrm{Cr@interface}} - E_{\mathrm{Cr@bulk}}, \tag{1}$$

where $E_{\mathrm{Cr@interface}}$ and $E_{\mathrm{Cr@bulk}}$ denote the total energies with Cr located at the WC/Co interface and within the Co bulk, respectively. Accordingly, negative $E_{\mathrm{b}}$ values indicate favorable interfacial segregation. The segregation energies were predominantly negative, reaching a minimum of approximately -0.25 eV/atom, with a distribution peak near -0.22 eV/atom (Fig. 2a). These results indicate a strong thermodynamic driving force for Cr segregation to the WC/Co interface.

To identify the local structural factors governing the site preference of Cr, we trained an extreme gradient boosting (XGBoost) regression model using the six local stress components, centrosymmetry parameter (CSP), atomic volume and coordination number as descriptors, with 10% of the data reserved for testing[27]. The model yielded RMSEs of 2.43 and 7.08 meV for the training and test sets, respectively. The corresponding $R^2$ values were 0.998 and 0.988, demonstrating that these local descriptors accurately predict the Cr segregation energies at different sites (Fig. 2b). Shapley additive explanations (SHAP) analysis further identified $\sigma_{yy}$ as the dominant descriptor, with higher $\sigma_{yy}$ values generally contributing to lower predicted segregation energies (Fig. 2c, d). Spatial maps further showed that regions of high $\sigma_{yy}$ closely coincide with favorable segregation sites, particularly near misfit-dislocation nodes and lines (Fig. 2e, f). These correspondences indicate a strong association between the heterogeneous stress field generated by the misfit-dislocation network and the site-preference of Cr.

We then examined how these site preferences translate into Cr distributions at finite concentrations using hybrid Monte Carlo/molecular dynamics (MC/MD) simulations with nominal Cr contents of 1-10 at.% in Co. The configurations relaxed at 0.1 K showed that Cr preferentially accumulated at misfit-dislocation nodes at low Cr contents. As the Cr content increased, the segregation regions gradually extended along the misfit-dislocation lines (Fig. 2g, h). This spatial distribution was consistent with the static segregation energies and local stress fields.

To examine Cr redistribution at elevated temperature, we performed additional MC/MD

simulations at 900 K, close to the estimated kinetic freezing temperature of 929.6 K derived from the characteristic diffusion length (Supplementary Fig. S3). The interfacial Cr enrichment increased continuously with increasing bulk Cr content, accompanied by changes in the concentration profile (Fig. 2i). At 7.5 at.% Cr, the concentration in the first atomic layer adjacent to the interface reached 22.4 at.%. When the Cr content increased to 10 at.%, the concentration peak shifted to the second interfacial layer. The simulated concentration profile at approximately 10 at.% Cr agreed well with the APT results for a sample containing approximately 10.21 at.% Cr[10]. The agreement encompassed both the enrichment magnitude and the overall concentration trend, providing experimental support for the predicted finite temperature Cr segregation behavior.

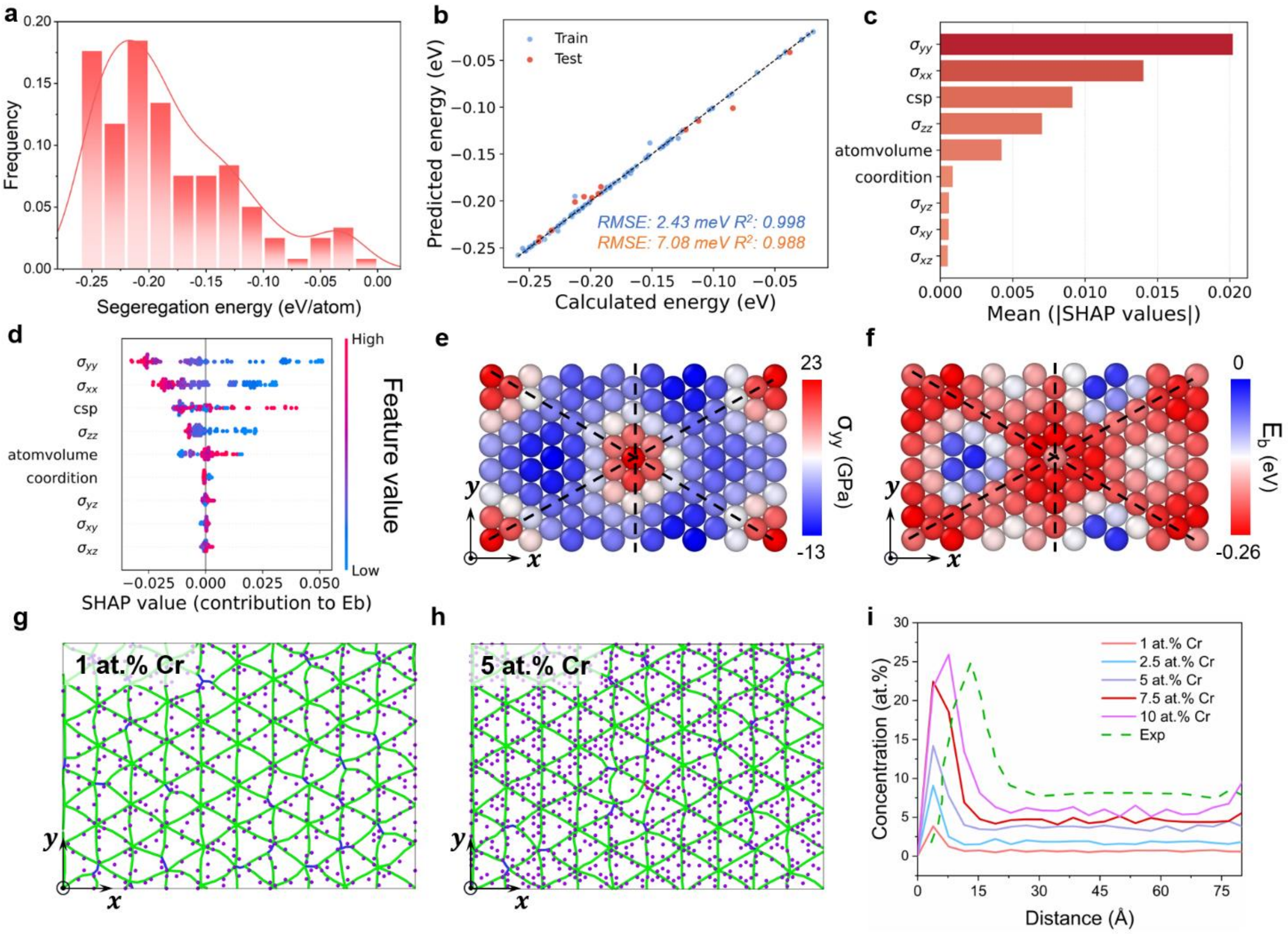

**Fig. 2 | Cr segregation behavior at the WC/Co interface.** **a** Distribution of Cr segregation energies across different interfacial atomic sites. **b** Comparison between the segregation energies predicted by the XGBoost model and the NEP-calculated values. Blue and red points denote the training and test datasets, respectively. **c** Mean absolute SHAP values of the local structural descriptors, including the six stress components, centrosymmetry parameter (CSP), atom volume and coordination number,

respectively. **d** SHAP contributions of the individual features to the segregation energy, $E_b$. **e, f** Spatial distributions of $\sigma_{yy}$ and $E_b$ within the smallest periodic repeat unit of the misfit-dislocation network. Black dashed lines indicate the misfit-dislocation network. **g, h** Interfacial Cr (purple spheres) distributions at nominal concentrations of 1 at.% and 5 at.% Cr, respectively, after relaxation by combined MC/MD simulations for 1 ns at 0.1 K, green lines represent misfit-dislocations. **i** Cr concentration profiles normal to the interface after 1 ns of MC/MD simulations at 900 K. The interface is located at zero distance. The green dashed line represents the experimental concentration profile obtained by atom probe tomography (APT) for a sample containing approximately 10.21 at.% Cr.

## Effects of Cr on dislocation emission and interfacial sliding

After establishing the segregation behavior of Cr at the WC/Co interface, we used equilibrated configurations obtained from MC/MD simulations at 900 K as initial structures, and investigated how Cr segregation affects interfacial mechanical behavior, focusing first on dislocation emission. Figs. 3a-c show the stress-strain curves under uniaxial tension along $y \parallel [11\bar{2}]_{Co}$ and $x \parallel [\bar{1}10]_{Co}$, and biaxial tension in the x-y plane. Under all three loading modes, the first stress drop corresponded to partial-dislocation nucleation at the interface and subsequent emission into the Co phase, accompanied by stacking fault formation and expansion. As the Cr content increased from 0 to 7.5 at.%, the critical emission stress progressively decreased, from 25.5 to 21.6 GPa under loading along $y$, from 18.5 to 17.0 GPa along $x$, and from 30.7 to 29.0 GPa under biaxial loading. These results indicate that Cr segregation facilitates the nucleation and emission of partial dislocations from the interface.

To clarify the energetic origin of the Cr-assisted partial-dislocation emission, we calculated the intrinsic and unstable stacking-fault energies (ISF and USF) of Co at different Cr contents using both NEP and DFT (Fig. 3d). Both methods predicted similar concentration-dependent trends, although DFT generally gave lower ISF values. The NEP-predicted ISF decreased continuously from approximately -72 $mJ/m^2$ for pure Co to approximately -178 $mJ/m^2$ at 15 at.% Cr. By contrast, the USF varied only modestly over 0-15 at.% Cr and increased appreciably at 20 at.% Cr. The USF characterizes shear barrier to stacking-fault formation, whereas the ISF governs the energetic stability of the resulting fault. A lower ISF therefore reduces the fault-area contribution to the energy of an expanding partial-dislocation loop, favoring its growth into Co by stabilizing the stacking fault enclosed. As interfacial dislocation nucleation also depends on the combined effects of the ISF, USF and local interfacial structure[18,28,29], the distinct concentration dependences of these energies suggest stacking-fault stabilization as an important contributor to the lowered partial-dislocation emission stresses at Cr-containing interfaces.

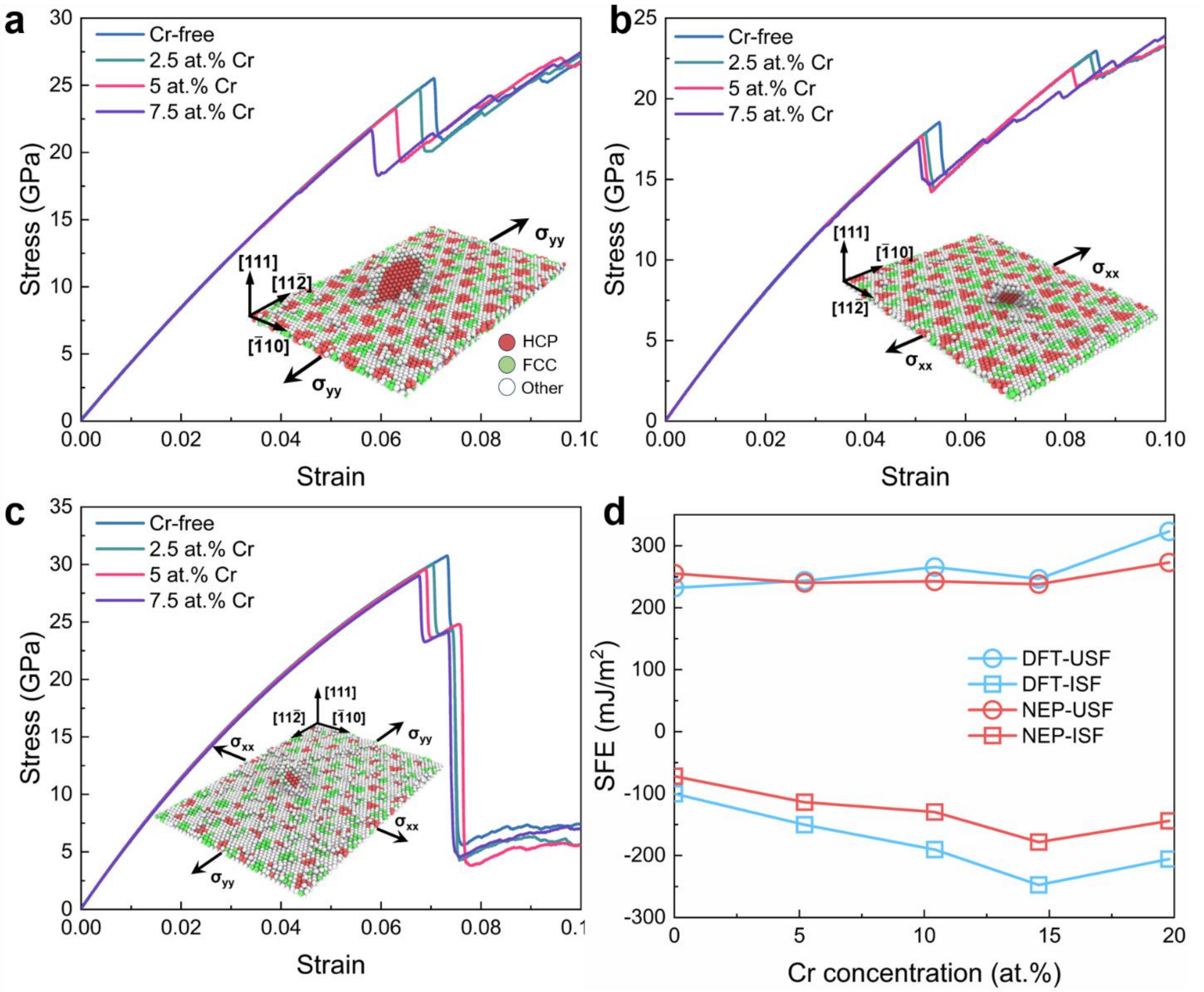

**Fig. 3 | Effect of Cr on partial dislocation nucleation at the WC/Co interface.** **a-c** Stress-strain curves at 300 K for WC/Co interfaces with different Cr contents under uniaxial tension along $y \parallel [11\bar{2}]_{Co}$, uniaxial tension along $x \parallel [\bar{1}10]_{Co}$, and biaxial tension along the $x$ and $y$ directions, respectively. The insets show atomic configurations of the system containing 5 at.% Cr during partial-dislocation emission into Co and the accompanying stacking-fault formation. Atoms are colored according to their local structures identified by common neighbor analysis: red, green and white denote HCP, FCC, and other or unidentified structures, respectively. **d** Cr-concentration dependence of the

ISF and USF of Co calculated using DFT and the NEP.

In contrast to the lower emission stresses, Cr addition increased the resistance to WC/Co interface sliding. Fig. 4a, b shows the stress-strain curves of interfaces with different Cr contents under shear along $y$ and $x$, respectively. For the Cr-free interface, the shear stress remained close to zero in both directions, indicating low resistance to glide of the misfit-dislocation network. The Cr-containing interfaces instead exhibited periodic stress accumulation and release, with the stress amplitude increasing with Cr content. This strengthening effect was strongly direction-dependent. At 7.5 at.% Cr, the maximum positive shear stress reached approximately 0.58 GPa along y and 0.64 GPa along x, indicating comparable peak sliding resistance in the two directions. The stress waveforms, however, differed. Shear along y produced alternating larger and smaller positive peaks, reaching approximately 0.58 and 0.29 GPa, respectively, whereas shear along x produced successive positive peaks of similar magnitude. Stress reversals occurred in both directions.

The two peak amplitudes during $y$-direction shear were associated with successive pinning and depinning of network junctions and line segments. At 2.5 at.% Cr, sparsely distributed Cr clusters acted as pinning sites for the moving network (Fig. 4c). Depinning of a network junction occurred at the first, larger stress peak as the network translated along $y$. The moving dislocation line subsequently encountered the same cluster and became pinned again (Fig. 4d). Release of this more weakly pinned line segment produced the second, smaller peak. Further shear drove the network along y until a junction was pinned again (Fig. 4e). At 7.5 at.% Cr, the denser interfacial Cr-rich regions formed stronger pinning centres. The network junctions moved along $y$ but also deflected along $x$, producing local rearrangements of the network (Fig. 4f-h). Pinning was accompanied by pronounced bowing of dislocation segments, thereby generating a back stress that opposed subsequent glide and manifested as negative shear stress or stress reversal. These results show that although Cr segregation facilitates dislocation nucleation at the interface, it substantially increases resistance to interfacial sliding by pinning the misfit-dislocation network.

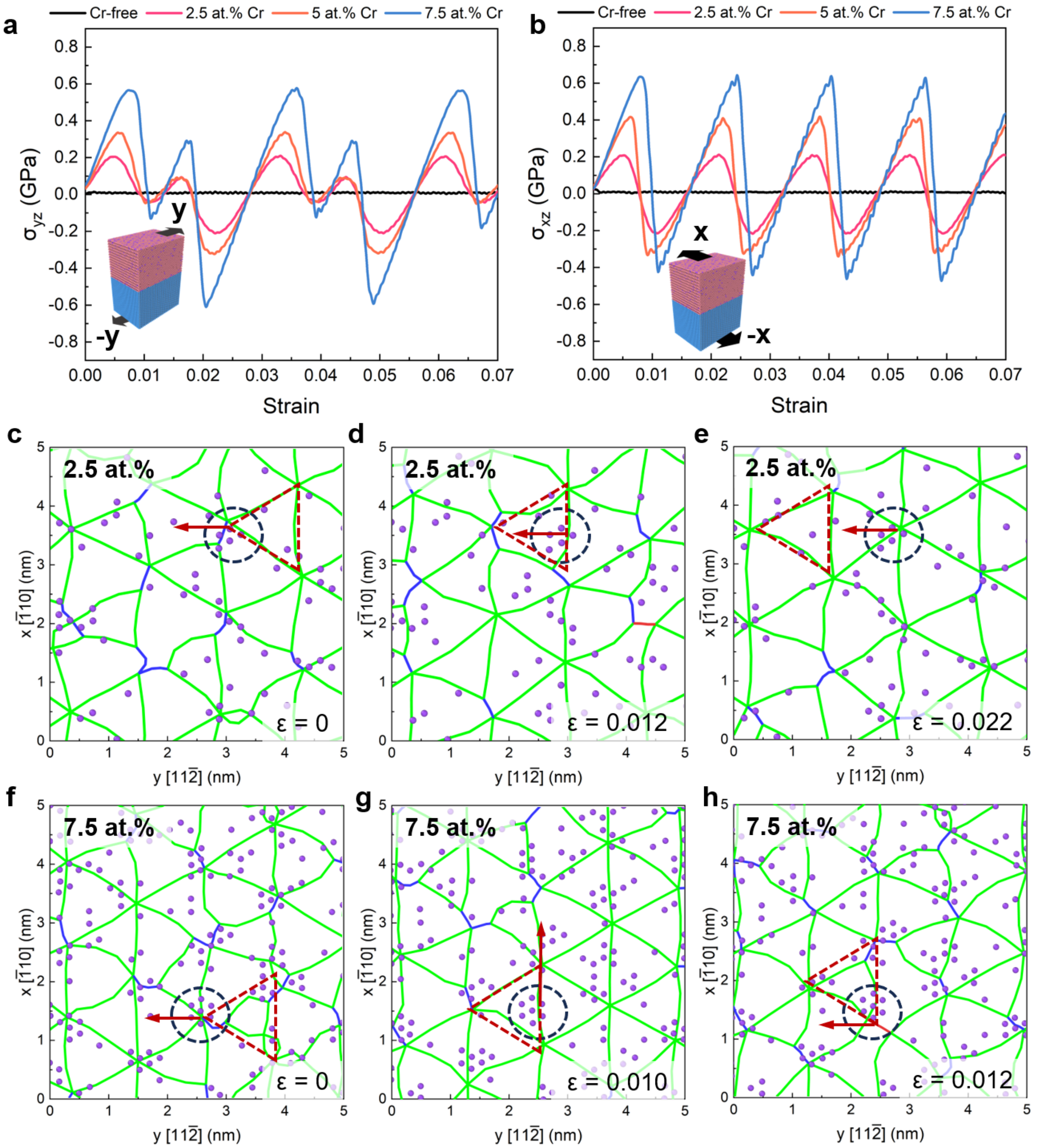

**Fig. 4 | Effect of Cr on sliding and pinning of the WC/Co misfit-dislocation network.** **a, b** Stress-strain curves at 300 K under shear along the $y \parallel [11\bar{2}]_{Co}$ and $x \parallel [\bar{1}10]_{Co}$ directions, respectively. **c-e** Interfacial configurations of the system containing 2.5 at.% Cr sheared along the $y$ direction at strains of $\varepsilon = 0$, 0.012 and 0.022, respectively. **f-h** Interfacial configurations of the system containing 7.5 at.% Cr sheared along the same direction at strains of $\varepsilon = 0$, 0.010 and 0.012, respectively. Purple spheres denote Cr atoms, and green lines indicate the identified misfit-dislocation network. Red dashed

outlines track the same unit of the dislocation network at different strains, black dashed circles mark the same Cr cluster, and red arrows indicate the direction of motion of the dislocation network.

## Cr-dependent tensile failure at the WC/Co interface

Having examined the effects of Cr on dislocation emission and interfacial sliding under in-plane loading, we next investigated its influence on yielding and failure under tension normal to the WC/Co interface. All stress-strain curves exhibited two characteristic peaks (Fig. 5a). The first peak corresponded to interfacial yielding, marked by partial-dislocation emission from the interface and subsequent stacking-fault formation. The second peak corresponded to void nucleation near the interface. As the Cr content increased from 0 to 7.5 at.%, the first-peak yield stress decreased from approximately 19.0 to 14.5 GPa, consistent with the easier partial-dislocation emission observed under in-plane loading.

Following void nucleation, the loss of load-bearing capacity became more abrupt with increasing Cr content. In the system containing 7.5 at.% Cr, the stress rapidly approached zero, while the Cr-free and 2.5 at.% Cr systems exhibited a more gradual stress decay, suggesting a Cr-induced change in failure mode. Analysis of the atomic configurations at 15% strain further confirmed this transition (Fig. 5c). In the Cr-free and low-Cr systems, damage occurred mainly through void nucleation and growth within the Co phase, while the interface remained partially connected. With increasing Cr content, damage progressively localized at the WC/Co interface and ultimately developed into a nearly continuous interfacial crack.

To quantify these differences, we integrated the stress-strain curves over 0-25% strain for four Cr concentrations to obtain the deformation work density (Fig. 5b). The mean deformation work density shows a linear decreasing trend with increasing Cr content, from about 1.56 $GJ/m^3$ in the Cr-free system to 0.80 $GJ/m^3$ at 7.5 at.% Cr, suggesting that Cr segregation notably embrittles the WC-Co interface. Consistent with this trend, previous experiments on cemented carbides containing VC or $Cr_3C_2$ reported an enhanced tendency for intergranular fracture associated with interfacial solute segregation[9]. Together, these results show that Cr segregation reduces the normal fracture resistance of the WC/Co interface, shifting failure mode from void growth within Co towards more abrupt separation at the WC/Co interface.

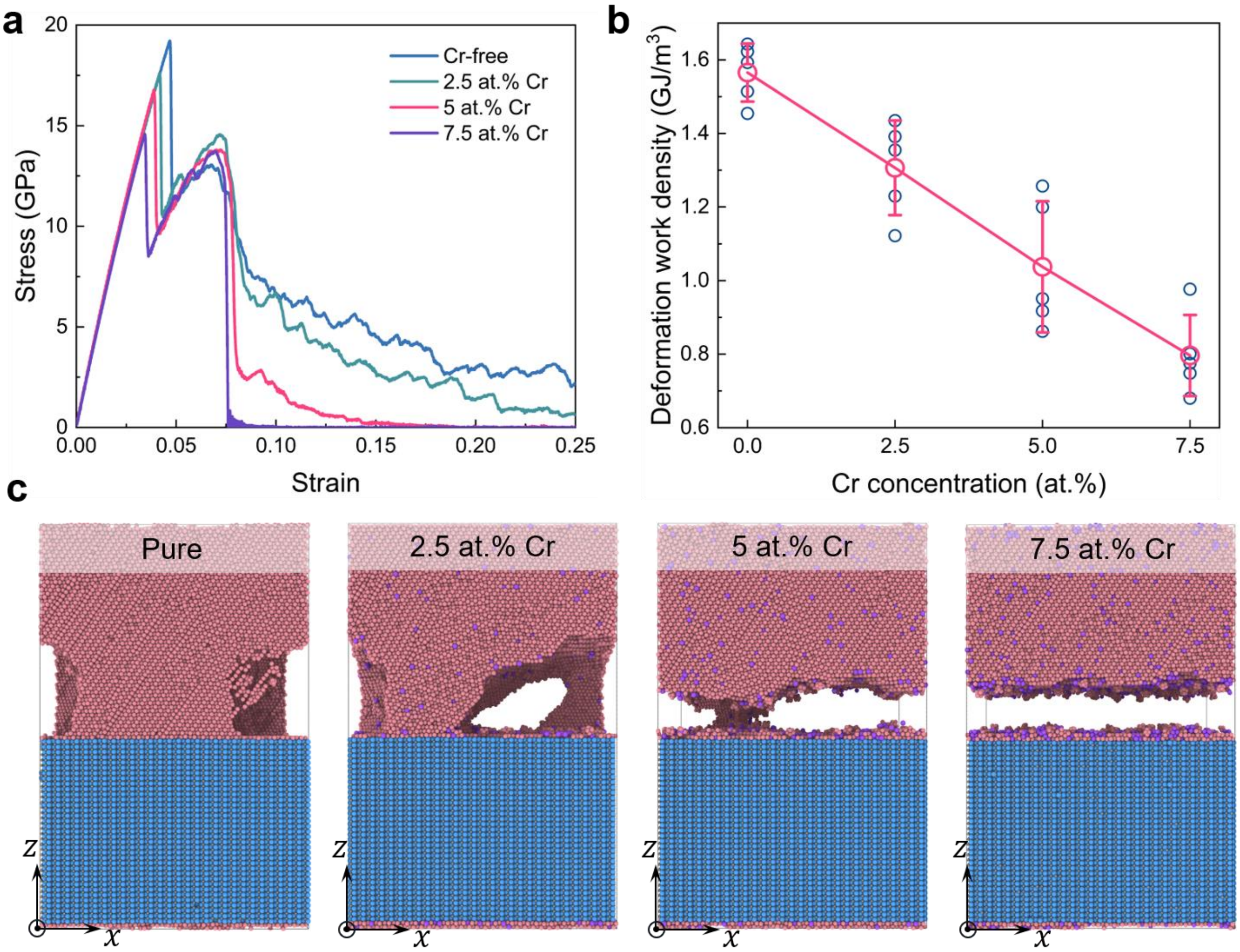

**Fig. 5 | Cr-dependent tensile response and damage localization at the WC/Co interface.** **a** Stress-strain curves at 300 K for WC/Co interfaces with different Cr contents under tension along the $z \parallel [111]_{Co}$ direction. **b** Deformation work density as a function of Cr content, calculated by integrating the stress-strain curves over the strain range of 0-25%. Five independent simulations were performed for each Cr content using identical simulation parameters. Blue open circles denote individual simulation results, pink open circles connected by lines denote the mean values, and error bars indicate the standard deviation. **c** Atomic configurations of the Cr-free WC/Co system and systems containing 2.5, 5 and 7.5 at.% Cr at a strain of $\varepsilon = 15\%$. Blue, grey, pink and purple atoms denote W, C, Co and Cr, respectively.

## Effect of Cr on deformation and phase transformation in Co

In addition to segregating at the WC/Co interface, a substantial fraction of Cr remains dissolved in the Co binder phase (Fig. 2i). We therefore further examined its effect on the deformation mechanisms of Co. To better represent the dislocation environment of the actual binder phase, we constructed models containing approximately 5.3 million atoms with an initial dislocation density of $2.939 \times 10^{15}\ \mathrm{m}^{-2}$, and explored compositions including pure Co, Co-5 at.% Cr and Co-10 at.% Cr.

Under both tension and compression deformation, all three compositions underwent a strain-induced transformation from the FCC to the HCP structure. The fraction of HCP atoms increased continuously with strain and Cr content (Fig. 6a, e). At a tensile strain of 25%, the HCP fractions in the three systems were 23.9%, 33.0% and 43.8%, respectively (Fig. 6b-d). At the same compressive strain magnitude, these fractions reached 42.8%, 48.2% and 53.8%, respectively (Fig. 6f-h). This concentration dependence is consistent with the Cr-induced reduction in the ISF of Co(Fig. 3d). A lower ISF stabilizes the HCP stacking sequences generated by partial-dislocation motion, thereby promoting the FCC-to-HCP transformation. A similar SFE-mediated mechanism has been reported in Ru-alloyed systems[30].

Together, these results reveal distinct effects of Cr on deformation and damage in WC-Co cemented carbides, beyond its established role in grain-growth inhibition. At the WC/Co interface, Cr enrichment increases resistance to interfacial sliding, while facilitating partial-dislocation emission and promoting localized tensile failure. Within the Co binder, dissolved Cr promotes deformation-induced phase transformation and may provide a microscopic basis for enhanced work hardening. Nevertheless, the spatial and temporal scales of the present MD simulations limit their ability to capture the sustained dislocation multiplication, interactions and collective evolution underlying macroscopic work hardening, which remain challenging even in simulations involving hundreds of millions of atoms[31].

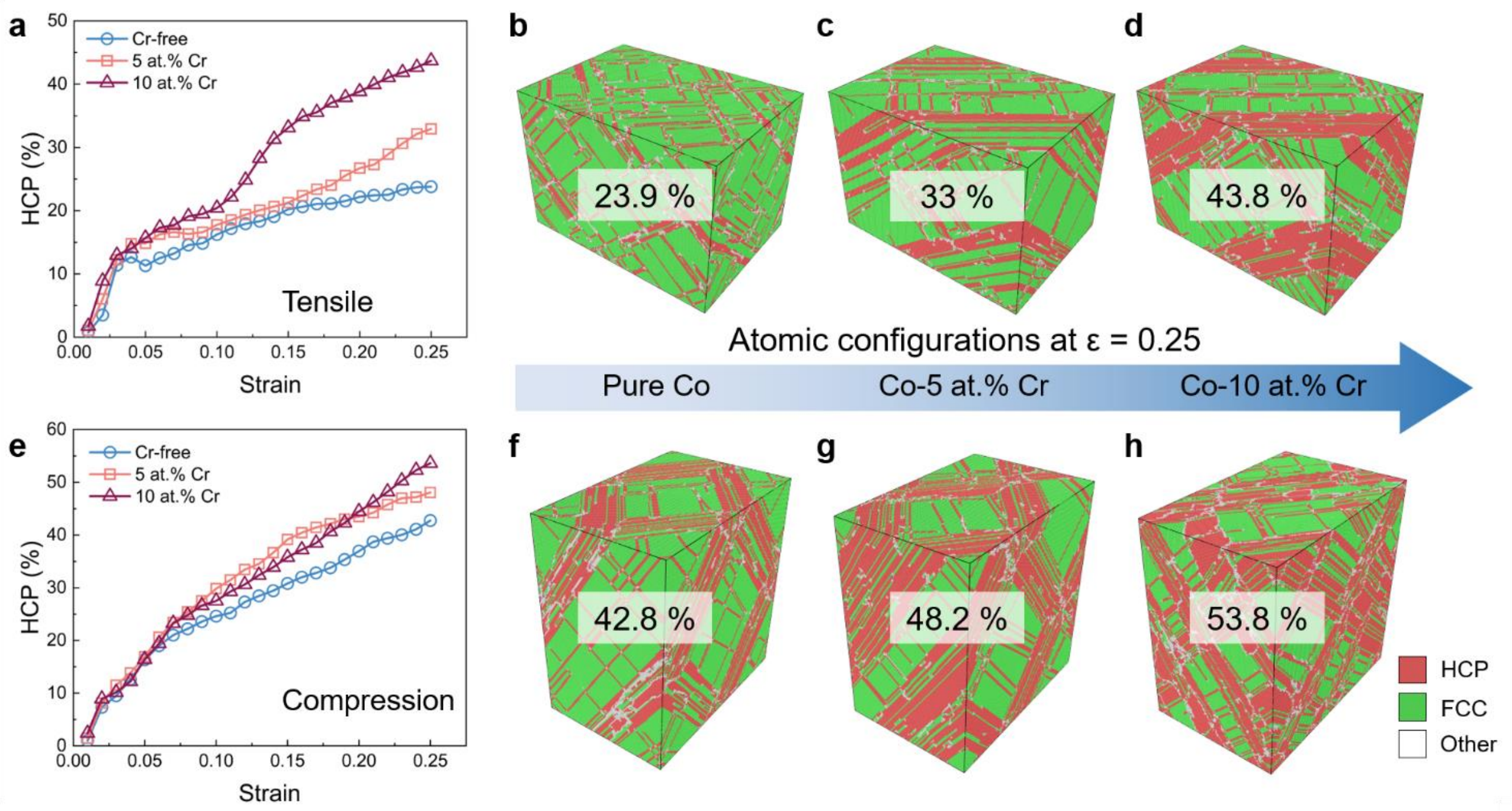

**Fig. 6 | Effect of Cr on deformation-induced FCC-HCP transformation in Co. a, e** Fraction of HCP atoms as a function of strain in pure Co, Co-5 at.% Cr and Co-10 at.% Cr under uniaxial tension and compression along the [001] direction, respectively. All systems had an initial dislocation density of $2.939 \times 10^{15}\ \mathrm{m}^{-2}$. **b-d** Atomic configurations of the three systems at a tensile strain of $\varepsilon = 25\%$. **f-h** Atomic configurations of the three systems at a compressive strain of $\varepsilon = 25\%$. Atoms are coloured according to their local crystal structures: red, green and white denote HCP, FCC, and other or unidentified structures, respectively. The fraction of HCP atoms in each configuration is shown in the semitransparent white box.

## Discussions

In summary, we developed a W-C-Co-Cr neuroevolution potential and employed it to investigate the effects of Cr on interfacial mechanics and binder deformation in WC-Co cemented carbides. Cr preferentially enriches at misfit-dislocation nodes at low concentrations, with enrichment extending along dislocation lines as the Cr content increases. This spatial distribution is consistent with the heterogeneous interfacial stress field, and the predicted Cr concentration profile agrees well with APT measurements. Increasing Cr content lowers the stress required for partial-dislocation emission while increasing resistance to interfacial sliding. Under normal tension, damage shifts from void growth within Co towards localized interfacial separation, accompanied by a more abrupt loss of load-bearing capacity. In the binder, dissolved Cr promotes strain-induced FCC-HCP transformation.

The Cr-induced reduction in intrinsic stacking-fault energy provides an energetic link between interfacial partial dislocation emission and binder transformation, whereas Cr-rich regions impede interfacial sliding by pinning the pre-existing misfit-dislocation network. Together, these findings show that Cr alters not only the resistance to deformation but also how plastic strain is accommodated and where tensile damage develops, extending its mechanical role beyond grain-growth inhibition.

# Methods

## DFT calculations

All first-principles calculations were performed within the density functional theory (DFT) framework using the Vienna Ab initio Simulation Package (VASP)[32,33]. Electron-ion interactions were described using the projector augmented-wave (PAW) method, and exchange-correlation effects were treated using the Perdew-Burke-Ernzerhof (PBE) functional within the generalized gradient approximation (GGA)[34,35]. Spin polarization was included in the calculations for systems containing Co and Cr. The W_sv and Cr_pv PAW potentials, which include semicore electrons as valence states, were used for W and Cr, respectively, whereas the standard PAW potentials were used for Co and C. A plane-wave energy cutoff of 500 eV was applied to all calculations. The convergence threshold for electronic self-consistency was set to $10^{-5}$ eV, and structural relaxation was continued until the force on each atom was below 0.01 eV $Å^{-1}$. Partial electronic occupancies were treated using the first-order Methfessel-Paxton smearing method with a smearing width of 0.1 eV[36]. For single-point energy calculations of periodic configurations, k-point meshes were generated automatically using KSPACING = 0.2. Ab initio molecular dynamics (AIMD) simulations were performed in the canonical (NVT) ensemble using a Nosé-Hoover thermostat with a time step of 0.5 fs. The Brillouin zone was sampled using a $1 \times 1 \times 1$ Γ-point mesh during the AIMD simulations.

## MLP development

This study employed the neuroevolution potential (NEP) framework developed by Fan et al. to train a MLP[37,38]. Within the NEP framework, the total energy of a system, $U$, is expressed as the sum of the local atomic energies:

$$U = \sum_{i} U_i \,. \tag{2}$$

The local energy $U_i$ of atom $i$ is treated as a function of its local atomic-environment descriptor vector, $\mathbf{q}^i = \{q_\nu^i\}_{\nu=1}^{N_{\text{des}}}$, and the nonlinear mapping between $U_i$ and $\mathbf{q}^i$ is represented by a single-hidden-layer feedforward neural network containing $N_{\text{neu}}$ neurons:

$$U_i = \sum_{\mu=1}^{N_{\text{neu}}} w_\mu^{(1)} \tanh\left( \sum_{\nu=1}^{N_{\text{des}}} w_{\mu\nu}^{(0)} q_\nu^i - b_\mu^{(0)} \right) - b^{(1)}. \tag{3}$$

Here, $\tanh(x)$ is the activation function of the hidden layer. $w_{\mu\nu}^{(0)}$ and $w_\mu^{(1)}$ denote the connection weights from the input layer to the hidden layer and from the hidden layer to the output node, respectively, whereas $b_\mu^{(0)}$ and $b^{(1)}$ are the corresponding biases of the hidden layer and output node. The descriptor vector $\mathbf{q}^i$ comprises radial and angular components, for which the cutoff radii were set to $r_{\text{c}}^{\text{R}} = 8\ \text{Å}$ and $r_{\text{c}}^{\text{A}} = 4\ \text{Å}$, respectively. The weight assigned to the force term in the loss function was set to $\lambda_f = 1$. In addition, a Ziegler-Biersack-Littmark (ZBL) short-range repulsive potential was incorporated to improve the description of atomic interactions at very short interatomic separations.

## MD calculations

All molecular dynamics (MD) and hybrid Monte Carlo/molecular dynamics (MC/MD) simulations were performed using GPUMD[39], with interatomic interactions described by the NEP potential developed in this work. A time step of 1 fs was used throughout. Before simulation, all initial configurations were energy-minimized using the fast inertial relaxation engine (FIRE) algorithm until the maximum force component was below $10^{-5}\ eV\ \text{Å}^{-1}$, followed by equilibration for 20 ps at the corresponding temperature and ensemble. Atomic configurations were post-processed and visualized using OVITO[40].

The WC/Co interface was represented by a bicrystal model with the $WC_{0001}/Co_{111}$ orientation relationship. The simulation cell measured $102.32\ \text{Å} \times 146.97\ \text{Å} \times 191.96\ \text{Å}$ and contained 265,530 atoms, with periodic boundary conditions applied in all three directions. The $x$, $y$, and $z$ axes were aligned with the $[\bar{1}10]$, $[11\bar{2}]$, and $[111]$ directions of Co, respectively. Cr segregation was investigated at Cr concentrations of 1, 2.5, 5, 7.5, and 10 at.%, whereas the interfacial mechanical simulations considered Cr-free systems and systems containing 2.5, 5, and 7.5 at.% Cr. The Cr concentration was defined relative to the Co binder phase as

$$c_{\mathrm{Cr}} = \frac{N_{\mathrm{Cr}}}{N_{\mathrm{Co}} + N_{\mathrm{Cr}}}. \tag{4}$$

Cr segregation was simulated using hybrid canonical MC/MD simulations at fixed composition. Separate simulations were performed at 0.1 and 900 K, with 0.1 K used to approximate the 0 K condition. Temperature during the MD segments was controlled using a Berendsen thermostat. MC trial moves were restricted to the Co binder phase and involved swaps of the atomic identities of Co and Cr. After every 100 MD steps, 200 MC moves were attempted and accepted or rejected according to the Metropolis criterion. Each MC/MD simulation was conducted for a cumulative MD time of 1 ns. We examined that this simulation period is sufficient to establish an equilibrium in Cr segregation.

The equilibrated configurations obtained from the 900 K MC/MD simulations were used as the initial structures for the interfacial mechanical tests and were further equilibrated at 300 K and zero external pressure in the NPT ensemble. Uniaxial tension was subsequently applied along $x[\bar{1}10]$, $y[11\bar{2}]$, and $z[111]$, while biaxial tension was applied in the x-y plane. Loading was imposed by continuously deforming the simulation cell at an engineering strain rate of $1 \times 10^{8}\ \mathrm{s}^{-1}$. During uniaxial loading, the transverse pressure components were maintained at zero; during biaxial loading, the pressure normal to the interface was maintained at zero.

Interfacial shear simulations were performed along the $x$ and $y$ directions. To suppress spurious interactions between periodic images normal to the interface, a 50 Å vacuum layer was introduced along the $z$ direction, and boundary layers approximately 10 Å thick were defined at the upper and lower surfaces. During shear loading, the lower boundary layer was fixed, the upper boundary layer was translated along the prescribed direction, and the remaining atoms were allowed to evolve dynamically. The simulations were performed in the NVT ensemble at 300 K with a shear strain rate of $1 \times 10^{8}\ \mathrm{s}^{-1}$.

To investigate the effect of Cr on the deformation-induced FCC-HCP transformation in the Co binder phase, pure Co, Co-5 at.% Cr, and Co-10 at.% Cr models were constructed. Each model consisted of a cubic FCC supercell approximately 38.7 nm in length, initially containing approximately 5.32 million atoms, with periodic boundary conditions applied in all three directions. The Co-Cr alloys were generated by randomly replacing the corresponding fraction of Co atoms with Cr. Six vacancy-type perfect prismatic dislocation loops with radii of approximately 45 Å were introduced into each model. The loops were located on the six crystallographically equivalent $\{110\}$ planes, with Burgers vectors of $a/2\langle 110 \rangle$ normal to the respective loop planes. The resulting initial dislocation density was approximately $2.939 \times 10^{15} \text{ m}^{-2}$. Uniaxial tensile and compressive loading was subsequently applied along the $[001]$ direction at 300 K, with the two transverse pressure components maintained at zero. Both tension and compression were performed at a strain rate of $5 \times 10^{8} \text{ s}^{-1}$ to a maximum strain magnitude of 25%.

## Acknowledgements

This work was financially supported by Advanced Materials-National Science and Technology Major Project (No. 2026ZD0624004)，National Natural Science Foundation of China (No.: 52401010; 12375260), Hunan Provincial Natural Science Foundation of China (No.: 2025JJ40005). State Key Laboratory Project of China Minmetals Corporation (No.: 2025GZYJ01). We acknowledge Hefei Advanced Computing Center for providing computing resources.

## Author contributions

**Zheng Zhong:** Methodology, Formal analysis, Investigation, Data Curation, Writing - Original Draft, Visualization. **Jianfeng Cai:** Methodology, Formal analysis, Investigation, Data Curation. **Hongjian Chen:** Writing - review & editing. **Yifan Zheng:** Writing - review & editing. **Jiacheng Shen:** Writing - Review & Editing. **Kaibo Zou:** Resources, Writing - review & editing. **Bowen Huang:** Writing - review & editing. **Zhuoming Xie:** Writing - review & editing. **Chao Yin**: Writing - review & editing. **Shequan Wang:** Writing - review & editing. **Hao Zhang:** Resources, Supervision, Writing - review & editing. **Wangyu Hu:** Resources, Supervision, Writing - review & editing. **Jie Hou:** Conceptualization, Methodology, Validation, Formal analysis, Resources, Data curation, Writing - Review & Editing, Supervision, Project administration, Funding acquisition.

## Data availability

The data generated and/or analyzed within the current study will be made available upon reasonable request to the authors.

## Competing interests

The authors declare no competing interests.